%% file: tapirv4.tex
\documentclass[preprint,12pt]{elsarticle}
\pdfoutput=1
\usepackage[utf8]{inputenc}
\usepackage{a4wide}
\usepackage{amsfonts}
\usepackage{amssymb}
\usepackage{amsmath}
\usepackage{siunitx}
\usepackage{graphicx}
\usepackage{booktabs}
\usepackage{array}
\usepackage{color}
\usepackage{ulem}
\usepackage[small,bf]{caption}
\usepackage{subcaption}
\usepackage[usenames,dvipsnames]{xcolor}
\usepackage{verbatim}
\usepackage{dsfont}
\usepackage{bbm}
\usepackage{hyperref}
\usepackage{listings}
\usepackage{titlesec}
\usepackage{cleveref}
\usepackage{xspace}
\usepackage{textcomp}
\usepackage[parfill]{parskip}

\Crefname{equation}{Eq.}{Eqs.}
\Crefname{figure}{Fig.}{Figs.}
\Crefname{table}{Tab.}{Tabs.}

\include{commands}

\hypersetup{%
  colorlinks=true, linktocpage=true, pdfstartpage=1, pdfstartview=FitV,
  breaklinks=true, pageanchor=true,
  pdfpagemode=UseNone,
  plainpages=false, bookmarksnumbered, bookmarksopen=true, bookmarksopenlevel=1,
  hypertexnames=true, pdfhighlight=/O,
  urlcolor=RoyalBlue, linkcolor=Maroon, citecolor=RoyalBlue,
  pdftitle={tapir 4.0: Increasing Efficiency for Increasing Precision},
  pdfauthor={Marvin Gerlach, Florian Herren and Martin Lang},
  pdfsubject={},
  pdfkeywords={},
  pdfcreator={pdfLaTeX},
  pdfproducer={LaTeX with hyperref}
}

\titleformat*{\section}{\Large\bfseries}
\titleformat*{\subsection}{\large\bfseries}

\journal{Computer Physics Communications}

\begin{document}

\begin{frontmatter}
\title{\vskip-3cm{\baselineskip14pt
    \begin{flushleft}
      \normalsize CERN-TH-2026-347\\ P3H-26-107\\SI-HEP-2026-31
  \end{flushleft}}
  \includegraphics[width=4cm]{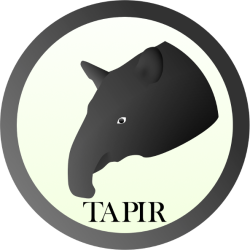}
  \vskip0.1cm
  \texttt{tapir 4.0}: Increasing Efficiency for Increasing Precision
  }

\author[a]{Marvin Gerlach}
\author[b]{Florian Herren}
\author[c]{Martin Lang}

\cortext[author] {\\\textit{E-mail addresses:} florian.herren@cern.ch, martin.lang@uni-siegen.de}
\address[a]{Independent Researcher}
\address[b]{CERN, Theory Department, CH-1211 Geneva 23, Switzerland}
\address[c]{Theoretische Teilchenphysik, Center for Particle Physics Siegen, Physik Department \\ and \\ Cluster of Excellence ``Color Meets Flavor'', \\ Universität Siegen, Walter-Flex-Strasse 3, 57072 Siegen, Germany}

\begin{abstract}
The current and future collider programmes will provide unprecedented amounts of high-precision experimental data which, for a meaningful interpretation in terms of fundamental models, needs to be confronted with equally accurate theory predictions.
Thus, theorists will have to push existing calculations to higher numbers of loops, external legs, and/or scales, posing tremendous conceptual, technical and computational challenges.\newline
In order to aid with these theoretical challenges we present an update of the program \texttt{tapir}---``Topologies, Amplitudes, Partial fractioning and Input for Reductions''.
A number of significant performance improvements as well as new features are discussed, which help with several tasks in \texttt{FORM}-based higher-order calculations.
\end{abstract}

\begin{keyword}
Feynman integrals, Higher-order calculations
\end{keyword}
\end{frontmatter}
\newpage
{\bf PROGRAM SUMMARY}

\begin{small}
\noindent
{\em Program Title:} \tapir                                       \\
{\em CPC Library link to program files:} (to be added by Technical Editor) \\
{\em Developer's repository link:} \href{https://gitlab.com/tapir-devs/tapir}{https://gitlab.com/tapir-devs/tapir} \\
{\em Code Ocean capsule:} (to be added by Technical Editor)\\
{\em Licensing provisions:} GPLv3  \\
{\em Programming language:} \python~$\geq3.10$, \texttt{C++17}                         \\
{\em Journal reference of previous version:} \url{https://doi.org/10.1016/j.cpc.2022.108544}    \\
{\em Does the new version supersede the previous version?:} Yes.    \\
{\em Reasons for the new version:} Performance bottlenecks have been significantly reworked and improved. Some new features have been added and numerous bugs have been resolved.    \\
{\em Summary of revisions:}  The implementation of both the coarse and fine minimisation are now significantly faster and produce full momentum mappings. Minimisation of diagrams with eikonal propagators is now supported. Additionally, a number of features has been added and numerous bugs have been resolved.  \\
{\em Nature of problem:}\\
Multi-loop computations require the automation of a large number of different tasks related to Feynman integral topologies. Among
them are the identification and minimisation of integral topologies, partial fraction decomposition of topologies in the case of linearly dependent propagtors as well
as mapping scalar products of loop momenta to scalar functions.\\
{\em Solution method:}\\
The minimisation of topologies is performed by comparison of their respective Nickel indices, even further minimisation utilizes Pak's algorithm.
To efficiently map scalar products of loop momenta to scalar functions \texttt{FORM} code is generated.\\

\end{small}

\newpage

\section{Introduction}\label{sec:intro}
The tremendous success of the Standard Model (SM) of particle physics as the currently best-known description of particle interactions at the most microscopic distances accessible to date relies on an interplay between advances in experimental techniques and technology, the increasing amount of valuable data collected by current experiments, e.g.\ at the Large Hadron Collider (LHC) and SuperKEKB on one side and the delivery of high-precision theory predictions for the observables measured at these facilities on the other side.
Improving the precision of predictions is one of the main challenges on the theory side for the preparation of the high-luminosity phase of the LHC (HL-LHC) and the Future Circular Collider (FCC) programmes.
A key ingredient in this endeavour are two- and three-loop scattering amplitudes including full electroweak corrections, as well as pseudo-observables at even higher orders \cite{deBlas:2025gyz}.

The computation of higher-order scattering amplitudes faces a number of challenges, each of which becomes significantly harder when going to higher orders in the coupling.
Firstly, the number of Feynman diagrams rapidly increases; for some state-of-the-art processes tens or hundreds of thousands need to be processed.
Secondly, the size of each Feynman diagram as a mathematical expression grows: the number of internal lines carrying propagators and the number of terms from e.g.\ Dirac or colour algebra increase by large factors.
Finally, the number and complexity of independent integrals becomes a challenge of its own.

A typical workflow in higher-order calculations consists of a chain of steps similar to the following:
\begin{enumerate}
    \item Generation of Feynman diagrams with the corresponding symbolic expressions.
    \item Resolution of colour algebra.
    \item Tensor reduction to express numerator vectors of loop momenta in terms of external four-vectors or tensors (such as $g_{\mu\nu} q^2$ and  $q_{\mu}q_{\nu}$).
    \item Resolution of Dirac algebra.
    \item Identification of integral families, i.e.\ sets of propagators and numerator scalar products forming scalar integrals.
    \item A pre-minimisation of the number of independent integral families.
    \item Integration-by-parts (IBP) reduction of the scalar integrals to a smaller set of independent so-called \textit{master integrals}.
    \item Solution of master integrals.
\end{enumerate}
A number of public and non-public programs exist to facilitate some of these tasks.
Regarding the generation of Feynman graphs and the mathematical expressions corresponding to them, the tools \qgraf{}~\cite{Nogueira:1991ex,Nogueira:2006pq} and \texttt{FeynArts} \cite{Kublbeck:1990xc,Hahn:2000kx} are widely used.
The resulting expressions can be treated with the help of programs such as \texttt{FormCalc} \cite{Hahn:1998yk}, \texttt{FeynCalc} \cite{Mertig:1990an,Shtabovenko:2016sxi,Shtabovenko:2025lxq} or the more specialized \texttt{MaRTIn} \cite{Brod:2024zaz}, which mostly rely on \texttt{Mathematica} or \FORM{}~\cite{Kuipers:2012rf,Ruijl:2017dtg,Davies:2026cci}.
Feynman rules for a given model can be calculated using e.g.\ \texttt{FeynRules}~\cite{Christensen:2008py,Alloul:2013bka} with its \texttt{UFO} format \cite{Degrande:2011ua,Darme:2023jdn}.
For the identification of Feynman integral families, their minimisation and elimination of linearly-dependent propagators, a plethora of tools has been developed, among them \texttt{DIANA} \cite{Tentyukov:1999is}, \texttt{q2e/exp} \cite{Harlander:1998cmq,Seidensticker:1999bb,q2eexp}, \texttt{TopoID} \cite{Hoff:2016pot}, \texttt{LIMIT} \cite{Herren:2020ccq}, \texttt{Feynson} \cite{feynson,Maheria:2022dsq}, \texttt{ALibrary} \cite{alibrary}, \texttt{HepLib} \cite{Feng:2021kha},  \texttt{FeAmGen.jl} \cite{Wu:2023qbr}, more recent versions of \texttt{FeynCalc}, \texttt{ANATAR} \cite{Duhr:2025oil} and \texttt{DiaGen} \cite{Czakon:2026cfu}. Similarly, multiple different tools for IBP reduction are available, such as \texttt{FIRE} \cite{Smirnov:2008iw,Smirnov:2025prc}, \texttt{Reduze} \cite{Studerus:2009ye,vonManteuffel:2012np}, \texttt{LiteRed} \cite{Lee:2013mka}, \texttt{Kira} \cite{Maierhofer:2017gsa,Lange:2025fba}, \texttt{FiniteFlow} \cite{Peraro:2019svx} and \texttt{Blade} \cite{Guan:2024byi}.

The program \tapir{}~\cite{Gerlach:2022qnc} was published in order to facilitate a number of individual tasks of the tool chain.
It helps in transforming Feynman graphs generated by \qgraf{} into symbolic expressions, allows for filtering certain diagram classes, identifies integral families, eliminates linearly-dependent propagators through partial-fraction decomposition, minimises them by means of two different, consecutive algorithms, and prepares the input to IBP reduction programs.
Concerning the identification and minimisation of integral families, the relevant algorithms have been part of \tapir{} from its initial release (with version number 3).
The program has been successfully used in some frontier calculations, see e.g.~Refs.~\cite{Gerlach:2022hoj,Egner:2024azu,Fael:2024vko,Davies:2025ghl,Nierste:2025muk,Harlander:2025jrm,Lang:2025ios,PetitRosas:2026iuq}.
However, the requirements of current benchmark calculations have made evident the need for a substantial revision of this central part of \tapir{}, mostly in terms of performance.

In this paper, we summarise these revisions and also present the most relevant new features and bug fixes of \tapir{} since the initial publication.
The remainder of the manuscript is structured as follows.
In \Cref{sec:minimisation}, we set up the notation and terminology and discuss notable changes and improvements regarding the minimisation of Feynman integral topologies or families.
We show benchmarks for a number of processes at various levels of complexity in the last subsection of \Cref{sec:minimisation}.
The mostly independent changes regarding new features or the resolution of bugs are outlined in \Cref{sec:furtherchanges}.
A short conclusion is drawn in \Cref{sec:conclusion}.

\section{Feynman integral topology minimisation}\label{sec:minimisation}
\subsection{Symanzik polynomials}\label{subsec:symanzik}
Tensor reduction of loop integrals leads to scalar integrals that can be categorised into different \textit{integral families}, defined by their set of independent propagators and numerator scalar products, $\{D_i \}$.
At the level of individual Feynman diagrams, one expresses the graph in terms of propagators and scalar products as well (an integral \textit{topology}), however, they need not be linearly independent.
The methods and implementations we discuss in this work apply to either case, thus we will use the terms \textit{integral family} and \textit{topology} almost synonymously.
The Feynman integrals are then written in terms of the elements of the integral family raised to some powers (\textit{indices}) as
\begin{equation}\label{eq:intrep1}
    I(a_1,\ldots,a_N) = \int\ldots\int \frac{\mathrm{d}^d k_1 \ldots \mathrm{d}^d k_L}{(2\pi)^{Ld}} \prod_{i=1}^N \frac{1}{D_i^{a_i}} \,.
\end{equation}
Here, we assume dimensional regularisation in $d$ dimensions and $L$ denotes the number of loops.
Irreducible scalar products occurring in the numerator are specified by negative values of the corresponding indices $a_i$.

A common method to compute loop integrals is the introduction of Feynman parameters $x_i$, which allows to perform the integration over loop momenta at the expense of introducing additional integrations over these parameters.
Once the loop momenta are integrated out, the integral of \Cref{eq:intrep1} takes the form \cite{Heinrich:2020ybq}
\begin{equation}\label{eq:intfamilyasUandF}
    I(a_1,\ldots,a_N) = \frac{i^L}{(4\pi)^{\frac{dL}{2}}} \frac{\Gamma\left(a-\frac{dL}{2}\right)}{\prod_{i=1}^N \Gamma(a_i)} \int\limits_0^\infty \ldots \int\limits_0^\infty \left(\prod_{i=1}^N \mathrm{d} x_i x_i^{a_i-1} \right) \delta(x-1) \, \frac{\pU^{a-\frac{(L+1)d}{2}}}{\pF^{a-\frac{Ld}{2}}} \,,
\end{equation}
with $x \equiv x_1 + \ldots + x_N$ and $a \equiv a_1 + \ldots + a_N$.
The \textit{Symanzik polynomials} \pU and \pF can be computed as follows.
For an $L$-loop integral family with quadratic denominators $D_i = m_i^2 - P_i^2$, we express the internal momenta in terms of the $L$ independent loop momenta $k_r$ as $P_i = \sum_{r=1}^L \lambda_{ir} k_r + E_i$, where $E_i$ is the combination of independent external momenta flowing through line $i$ and $\lambda_{ir} \in \{0,\pm 1\}$.
We then write
\begin{equation}\label{eq:propdecompMatrices}
    \sum_{i=1}^N x_i (P_i^2 - m_i^2) = \sum_{r,s=1}^L A_{rs} k_r \cdot k_s + 2 \sum_{r=1}^L b_r \cdot k_r + c \,,
\end{equation}
with a symmetric $L \times L$ matrix $A$, a vector $b$ of four-vectors and a scalar expression $c$, see e.g.~Ref.~\cite{Bogner:2010kv}.
The Symanzik polynomials are then given by
\begin{equation}\label{eq:symUAndFDef}
    \pU = \det(A) \,, \qquad \qquad \pF = \det(A) \, \left[ \sum_{r,s=1}^L \left(A^{-1}\right)_{rs} b_r \cdot b_s - c \right] \,.
\end{equation}

If an integral family contains eikonal propagators $D_i = -v_i \cdot P_i$ with four-vectors $v_i$ in addition to quadratic ones, the corresponding contributions $\sum_i x_i v_i \cdot P_i$ enter $b$ and $c$ of \Cref{eq:propdecompMatrices}, but not $A$.
As a consequence \pU does not contain the Feynman parameters of eikonal lines.
The Symanzik polynomials \pU and \pF remain homogeneous of degrees $L$ and $L+1$, respectively, and the integral is determined by \Cref{eq:intfamilyasUandF} as for quadratic propagators.

\subsection{Topology minimisation}\label{subsec:topomini}
\begin{figure}
    \centering
    \includegraphics[width=\textwidth]{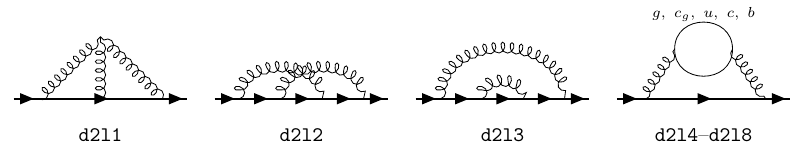}
    \caption{Feynman diagrams for the $b$-quark self-energy at two loops in QCD, with massive $b$ and $c$ quarks. The fat line denotes the $b$ quark, whereas the curly line represents a gluon. The solid loop in the last diagram indicates either a gluon ($g$), Fadeev-Popov ghost ($c_g$) or quark ($u$, $c$, $b$) loop.}
    \label{fig:dia2lSE}
\end{figure}
As an example we use the two-loop QCD $b$-quark self-energy with massive bottom ($M_1$) and charm ($M_2$) quarks; all light quarks are represented by the massless $u$ quark.
The eight diagrams\footnote{We discarded the scaleless diagram involving a four-gluon vertex already at diagram generation.} are shown in \Cref{fig:dia2lSE}.
The \file{config} file contains, among other settings, the lines
\begin{lstlisting}[language=tapirconf]
Bottom and charm quarks have masses M1 and M2, respectively
* tapir.mass fbq: M1
* tapir.mass fcq: M2
\end{lstlisting}
defining all non-zero masses.
A simple \tapir{} run without any minimisation settings can be done using
\begin{lstlisting}[language=shell]
$ ./tapir -c example/benchmark/massiveQCD/massiveQCD_example.conf -q example/benchmark/massiveQCD/qlist_2lQSE. -f example/benchmark/massiveQCD/topo2l_unreduced
\end{lstlisting}
which will produce $8$ \file{topology} files in the directory specified with \texttt{-f}, one for each diagram.

The basic recipe for the minimisation of Feynman integral families is usually referred to as \textit{Pak's algorithm} \cite{Pak:2011xt}, a prescription to obtain a canonical form for \pU and \pF; its implementation in \tapir{} has been described in the previous paper \cite{Gerlach:2022qnc}.
Usually, the combinations $\pU + \pF$ or $\pU \cdot \pF$ are ordered canonically, that is, a renaming of Feynman parameters is found such that the resulting polynomials depend only on the integral family, but not on the original labelling; the previously released version of \tapir{} used $\pU \cdot \pF$.
If a renaming of Feynman parameters can be found such that $\pU_A \cdot \pF_A$ of integral family $A$ is identical to $\pU_B \cdot \pF_B$ of integral family $B$, the two integral families are equivalent, in which case \tapir{} constructs the corresponding momentum replacement.
This procedure will find mappings between integral families with the same number of lines.
Mappings onto subsectors are discussed in \Cref{subsec:subsectormapping}.

In practice, this so-called \textit{fine minimisation} is a combinatorially expensive method. To mitigate this bottleneck \tapir{} possesses an additional \textit{coarse minization}, i.e.\ a pre-filter, also referred to as \textit{Nickel filter} \cite{Nickel:1977nic,Batkovich:2014bla,mckay2013practicalgraphisomorphismii}.
The latter compares Feynman diagrams with quadratic propagators only at the graph level via the \textit{Nickel index}, described in some detail in the previous \tapir{} release \cite{Gerlach:2022qnc}.

A few noteworthy changes have been implemented in the Nickel filter since the initial release of \tapir{}.
Two bugs have been identified and removed, one of which caused the index to be dependent on the line numbers if parallel lines of different mass (including massless lines) existed.
This behaviour caused the Nickel index to miss mappings in some occasions and made it non-canonical.
In addition, the search for vertex labellings has been modified.
Previously, for each of the $v!$ vertex labellings of a graph with $v$ vertices the full Nickel notation was computed.
In the current release, vertex labels are assigned one after another.
As soon as the labels $0,\ldots,k-1$ are given, the first part of the Nickel notation is uniquely determined and can already be compared lexicographically against the best notation found so far.
If it is lexicographically larger, no completion by the remaining unfixed vertex labels can make the current notation smaller, and hence further labeling efforts can be preempted.
This allows to significantly reduce the number of full Nickel notations that need to be computed.

Applying the Nickel filter (\texttt{-m}) reduces the number of unique topologies to six, since the integral families with $g, c_g$ and $u$ loops have identical graphs when taking masses as edge colouring into account.

Unfortunately, even with the Nickel index as a first stage to reduce the number of topologies entering the second, Pak-based stage, the past implementation using \texttt{SymPy} \cite{Meurer:2017yhf} turned out to be far too slow for more complicated processes, e.g.\ three-loop calculations with more than two external legs.
With the current release we have therefore abandoned the \texttt{SymPy} representation in favour of a tuple representation in plain \texttt{python} (with the exception of the numerical coefficients which are represented as \texttt{fractions.Fraction} objects).
In order to give an example for the tuple representation, we consider the integral family of the diagram \texttt{d2l1},
\begin{equation}\label{eq:d2l1def}
    \texttt{d2l1:} \qquad \left\{M_1^2-k_1^2, M_1^2-k_2^2, -(k_1-q)^2, -(k_2-q)^2, -(k_1-k_2)^2 \right\} \,,
\end{equation}
with $q$ denoting the external momentum.
Using \Cref{eq:symUAndFDef}, the Symanzik polynomials read
\begin{align}
    \pU &= x_1 x_2 + x_1 x_4 + x_1 x_5 + x_2 x_3 + x_2 x_5 + x_3 x_4 + x_3 x_5 + x_4 x_5 \,, \\
    \pF &= M_1^2 (x_1 + x_2) \pU - q^2 \left[x_1 x_2 x_3 + x_1 x_2 x_4 + x_1 x_3 x_4 + x_1 x_3 x_5 + x_1 x_4 x_5 + x_2 x_3 x_4 \right. \notag \\
    & \qquad \qquad \qquad \qquad \qquad \qquad  \left. + x_2 x_3 x_5 + x_2 x_4 x_5 \right] \,.
\end{align}
For the tuple representation of each individual term of a polynomial we choose the format \texttt{(tuple, tuple, coefficient)}, such that in the internal representation
\begin{align*}
    x_1 x_4 \qquad &\rightarrow \qquad \texttt{((1,0,0,1,0), (), 1)} \,, \\
    M_1^2 x_1^2 x_2 \qquad &\rightarrow \qquad \texttt{((2,1,0,0,0), (("M1", 2),), 1)} \,, \\
    -q^2 x_1 x_2 x_4 \qquad & \rightarrow \qquad \texttt{((1,1,0,1,0), (("q",2),), -1)} \,.
\end{align*}
The first tuple collects the exponents of the Feynman parameters; in \pU it has $L$ entries equal to $1$, in \pF the sum of its elements is $L+1$.
All masses and external momenta together with their exponents are represented in the second tuple; finally, the last element of the tuple is the numerical coefficient of the monomial.
The individual terms of a polynomial are combined into a tuple as well, and finally \pU and \pF are also represented within a single tuple, i.e.\ the application of Pak's algorithm finds a canonical sorting of the pair (\pU, \pF) simultaneously.

Implementing the canonical sorting algorithm at the level of the tuple representation led to a significant speedup compared to the old \texttt{SymPy}-based routines.
However, an even more significant performance improvement arose because it was possible to port this representation of Pak's algorithm to integer matrices, on which the canonical ordering could be run by a \texttt{C++} module using \texttt{Cython} \cite{Behnel:2011ddo}.
In order to do so, the monomials of $(\pU,\pF)$ are written as the rows of a matrix, one row per monomial.
Within each row, the $N$ Feynman parameter exponents $a_i$ take the columns $i=1,\ldots,N$.
The remainder of the monomial, such as $2 M_1^2$ or $-q^2$, together with information on whether they occur in \pU or \pF, is taken in a tuple representation.
In order to use an all-numeric implementation of Pak's algorithm it is then enough to simply enumerate the unique such tuples and keep the enumeration index as the zeroth column; only at the end the indices are converted back to symbolic expressions.

With this representation we ensure that the canonical sorting algorithm does not identify terms belonging to different Symanzik polynomials, or terms with different invariants or coefficients.
Pak's algorithm \cite{Pak:2011xt} (see also Ref.~\cite{Gerlach:2022qnc}) then goes through the matrix column after column.
In each column, it tries all remaining unfixed Feynman parameter renaming combinations, sorts the rows, and keeps only those renaming choices that produce the lexicographically smallest column.
The result is a canonically ordered matrix representing both \pU and \pF at the same time; we refer to it as the \textit{canonical key}.
Thus, two integral families have the same canonical key if and only if they can be mapped by a renaming of Feynman parameters.

In some cases several parameter renamings can lead to the same canonically ordered matrix, implying a symmetry of $(\pU, \pF)$.
With the new implementation all such collisions are followed and merged if they later produce the same matrix; the corresponding pairs of renamings are stored.
It is possible to obtain the full symmetry group of the integral family as a subgroup of the permutation group of Feynman parameters, but in practice one rarely needs the explicit elements of the symmetry group.
For the example integral family of \texttt{d2l1}, we find a symmetry under simultaneous exchanges $x_1 \leftrightarrow x_2, x_3 \leftrightarrow x_4$, corresponding to $k_1 \leftrightarrow k_2$.

One addition to \tapir{} with the current release concerns the collapse of mapping chains and the full reconstruction of momentum mappings after application of the fine filter.
The coarse (Nickel) filter may map an integral family $I_A$ of diagram $D_A$ onto $I_B$, which may then be further mapped onto $I_C$ by the fine filter.
These mapping chains are now collapsed to a single mapping $I_A \to I_C$ and the momentum replacements are constructed such that the mapping file (generated with \texttt{-map MAPPINGFILE}) expresses all momenta of diagram $D_A$ in terms of the momenta of the integral family $I_C$.
This step involves reconstruction of momentum signs, since \pU and \pF are invariant under $P_i \rightarrow -P_i$ for each quadratic line.
In order to reconstruct the momentum signs in the mapping we require momentum conservation at every vertex and solve the remaining system of linear equations.
For eikonal lines the sign is fixed by the direction of the heavy particle, since $v \cdot k + i \epsilon$ and $-v \cdot k + i \epsilon$ are two different propagators.

\subsection{Subsector mapping}\label{subsec:subsectormapping}
By setting some of the Feynman parameters of an integral family to zero (contracting a line), one obtains \textit{sub-sectors}.
In many cases, integral families with fewer lines can be mapped to these sub-sectors of a larger one, further reducing the number of independent integral families.
At the level of Symanzik polynomials, contracting a line $x_i$ removes those monomials that contain $x_i$, while not affecting any other term.
Rather than setting Feynman parameters to zero in a polynomial and recomputing the tuple representation we contract lines directly using the tuple representation.
Then the new canonical key of the larger family with the contracted lines removed is computed and compared to the canonical key of the smaller family.
Depending on the numbers of lines of the larger and smaller integral families iterating over all possible contractions of multiple lines becomes a combinatorial limitation, while in practice only a tiny fraction of possible contractions can produce a valid mapping.

In order to exclude most contractions before having to compute the canonical key, we make use of a quantity that does not change under renamings of Feynman parameters, the \textit{renaming invariant} of an integral family.
It is a list of tuples containing the polynomial (whether it is \pU or \pF), the symbols, the coefficients and the non-vanishing exponents without an assignment of the names of Feynman parameters to them.
For example, the two terms $M_1^2 x_1^2 x_4$ and $M_1^2 x_2^2 x_3$ of \pF have the same element $(\pF, M_1^2, 1, (1,2))$ in the renaming invariant.
The individual terms of the renaming invariant can be sorted in an arbitrary but identical way for all integral families.
It is evident that they do not change under a renaming of Feynman parameters.

Four necessary conditions for a successful mapping of a smaller integral family $I_S$ onto a sub-sector of a larger family $I_L$ ensure that most candidate contractions and families can be ruled out before the full canonical key needs to be computed and compared:
\begin{enumerate}
    \item Each entry that occurs in the renaming invariant of $I_S$ must occur in $I_L$ at least as often.
    \item A line can only be removed if its mass occurs in $I_L$ more often than in $I_S$.
    Eikonal lines are considered massless.
    \item After applying all contractions, each class of monomials, identified by their polynomial, symbols and coefficient, must contain the same number of monomials in both families.
    \item The renaming invariants of $I_S$ and $I_L$ with all applied contractions must be identical.
\end{enumerate}
These rules are computationally cheaper to apply than computing the full canonical key. In practice, this procedure excludes most candidates right away.
It is easy to verify that all of these conditions are necessary, however, they are not sufficient to ensure a mapping of an integral family onto a sub-sector of another one.
Only for those candidate families and contractions that survive the four necessary conditions do we compute the full canonical key and compare to the one of the smaller family.
Since integral families are processed in order of decreasing number of lines, smaller families are always mapped onto larger ones if possible.
However, in cases where a smaller family can be mapped onto sub-sectors of multiple larger families, the mapping behaviour depends on the order of diagrams in the input files.

Running the fine filter (\texttt{-M}) without additional settings on the two-loop self-energy example does not reduce the number of families any further because the problem chosen for illustration is too simple.
In cases with more diagrams it usually reduces the number of unique integral families, see e.g.\ the results in \Cref{subsec:benchmarks}.
The two options
\begin{lstlisting}[language=tapirconf]
* tapir.topo_remove_duplicate_lines
* tapir.topo_ignore_bridges
\end{lstlisting}
can be used to exclude multiple copies of identical propagators and propagators that do not depend on loop momenta from the minimisation procedure.\footnote{Both options have been part of \tapir{} version 3 already.}
If the user wishes to work with the \file{topology} files produced by \tapir{} it is advisable to include these options.
In the example above, after removing duplicate lines\footnote{In this example there are no bridges, i.e.\ lines without dependence on the loop momenta, in any diagram.}, the diagram \texttt{d2l3} and the diagrams with a gluon, ghost and $u$-quark loop become integral families with four denominators only and can be mapped onto sub-sectors of \texttt{d2l1}.
The diagram with an internal $b$-quark loop maps onto a sub-sector of \texttt{d2l2} and the one with a $c$-quark loop onto a sub-sector of \texttt{d2l7}.
Only three integral families remain, \texttt{d2l1} defined in \Cref{eq:d2l1def} as well as
\begin{align}
    &\texttt{d2l2:} \qquad \left\{ M_1^2-k_1^2, M_1^2-k_2^2, M_1^2-(k_1-k_2-q)^2, -(k_1-k_2)^2, -(k_1-q)^2 \right\} \,, \\
    &\texttt{d2l7:} \qquad \left\{ M_2^2-k_1^2, M_2^2-k_2^2, M_1^2-(k_1-k_2+q)^2, -(k_1-k_2)^2, -k_1 \cdot q \right\} \,,
\end{align}
where in the case of \texttt{d2l7} a scalar product has been added to complete the set of $L(L+1)/2 + L(E-1)$ independent scalar products of an $L$-loop integral with $E-1$ independent external momenta.

\subsection{Partial fraction decomposition and minimisation}\label{subsec:partfrac}
The original release of \tapir{} featured the decomposition of integral families with linearly dependent denominators by means of partial fraction decomposition.
Most of the methods remain unchanged, but two significant modifications have been made.
Firstly, the decomposition can be run in parallel and the rules are applied repeatedly as long as linearly dependent denominators remain.
Secondly, in analogy to the fine filter, for the minimisation the decomposed integral families are now compared using the term list representations of the Symanzik polynomials constructed from the propagators.
Only families whose renaming invariant is shared by some other family can potentially be mapped onto one another, and thus we compare the full canonical key only for these families.
\begin{figure}[t]
\centering
\begin{subfigure}[b]{.45\textwidth}
\centering
\includegraphics[width=\textwidth]{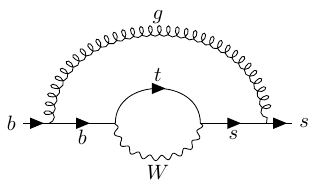}
\caption{}
\label{fig:2lflavSE}
\end{subfigure}
\hfill
\begin{subfigure}[b]{.45\textwidth}
\centering
\includegraphics[width=\textwidth]{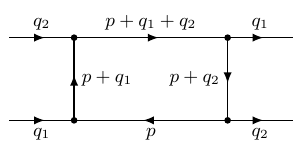}
\caption{}
\label{fig:1lboxforward}
\end{subfigure}
\caption{The two example diagrams have linearly dependent propagators even after removing duplicate lines. In diagram (a) the internal $b$ and $s$ lines both carry the same momentum $q - k_1$, but have different mass. The massless box diagram (b) yields a special kinematic configuration which leads to linear dependence of the propagators.}
\label{fig:exampleslindep}
\end{figure}

In many cases a partial fraction decomposition and further minimisation is not necessary.
The option \texttt{tapir.topo\_remove\_duplicate\_lines} ensures that lines with identical momenta and masses are present only once in a given integral family; for eikonal lines two lines are identical if they have the same directed momentum and four-vector.
Using \texttt{tapir.topo\_remove\_duplicate\_lines}, linearly dependent quadratic denominators can only occur if two lines have the same momentum and different mass, or if a diagram has more lines than independent scalar products.
An example of the former is given by the two-loop flavour-changing self-energy diagram of \Cref{fig:2lflavSE}, whereas the one-loop box diagram in forward kinematics of \Cref{fig:1lboxforward} is an example of the latter.
In both cases, partial fraction decomposition splits the integral families into smaller families with fewer lines.

For eikonal lines, however, linearly dependent propagators frequently occur, see e.g.\ \Cref{tab:benchmark} where in the examples involving eikonal lines the partial fraction minimisation leads to an increase in the number of integral families compared to the number after the fine minimisation.
We discuss the topology minimisation for eikonal lines in the next subsection.

\subsection{Topology minimisation with eikonal lines}\label{subsec:topomineikonal}
Eikonal propagators, i.e.\ propagators linear in the momentum, arise in applications such as heavy-quark effective theory (HQET) or soft-collinear effective theory (SCET).
The current release of \tapir{} adds a new option\footnote{The two independent previously implemented options \texttt{tapir.topo\_eikonal\_internal} and \texttt{tapir.topo\_eikonal\_external {[momenta]}} can be used to add combinations of eikonal scalar products to the topology functions defined in the \file{topology} files, in order to express the integrals in terms of a scalar function. They do not contain the relevant information for the minimisation of integral families involving eikonal propagators.}
\begin{lstlisting}[language=tapirconf]
* tapir.eikonal_particle [particle] : [vector]
\end{lstlisting}
that commands \tapir to treat the specified particle as having linear propagators in combination with a four-vector used in the scalar product with the momentum, e.g.\ $v_\mu$ in HQET or $n_\mu, \bar{n}_\mu$ in SCET.
The momentum $k$ of an eikonal line is defined to flow in the direction of the particle, such that the propagator is $1 / (v \cdot k)$ (in the case of HQET with four-vector $v_{\mu}$).

For the minimisation of integral families with eikonal lines, a special treatment becomes necessary. The propagators $1/(v \cdot k)$ and $1/(-v \cdot k)$ are considered distinct propagators due to their different $i \epsilon$ prescription. Thus, topologies with eikonal lines depend on the direction of the momentum flow. This additional direction information is incompatible with the Nickel index, which assumes undirected graphs. As a result, the coarse filter would not distinguish eikonal from massless quadratic lines. 
Hence, coarse minimisation of diagrams with eikonal lines is not supported. 

For the fine minimisation we use the same implementation of Pak's algorithm, with two modifications:
\begin{enumerate}
    \item The direction of an eikonal line must not be reversed.
    \item A diagram containing a closed loop of only eikonal lines has $\pU = 0$ and vanishes.
\end{enumerate}

\subsection{Benchmark}\label{subsec:benchmarks}
The redesign of the fine filter algorithm and the minor reworking of the Nickel filter led to significantly reduced runtime for topology minimisation of several orders of magnitude.
Since the previous implementation was effectively too slow to run non-trivial examples (in the fine-filter configuration) within an acceptable time limit, it is hard to quantify the speed-up exactly.
As an example, the time needed for the fine minimisation of the three-loop \texttt{gg} example in the \tapir{} repository went from $\geq 10$ hours down to $\leq 10$ seconds.
For more complicated examples, where we cannot obtain timings in the old implementation, we expect that due to the additional necessary conditions and the rewriting as a \texttt{C++} module the numbers reported for the \texttt{gg} example are only very conservative lower bounds.
Instead of trying to quantitatively assess the speed-up for those more complex cases, we simply report current benchmarks.
\begin{table}[t]
  \centering
  \scriptsize
  \sisetup{group-digits=integer, group-minimum-digits=5} 
  \begin{tabular}{lrc*{7}{r}}
    \toprule
    & & & {read} & \multicolumn{2}{c}{coarse} & \multicolumn{2}{c}{fine} & \multicolumn{2}{c}{all} \\
    \cmidrule(lr){4-4} \cmidrule(lr){5-6} \cmidrule(lr){7-8} \cmidrule(lr){9-10}
    example & diagrams & topologies / families & time & time & mem & time & mem & time & mem \\
    \midrule
    massless QCD@3 & \num{100} & \num{18} / \num{9} / \num{3} & \num{0.73} & \num{0.28} & \num{0.05} & \num{0.50} & \num{0.05} & \num{1.53} & \num{0.16} \\
    massless QCD@4 & \num{2002} & \num{204} / \num{46} / \num{11} & \num{1.30} & \num{1.44} & \num{0.26} & \num{3.74} & \num{0.49} & \num{6.81} & \num{0.57} \\
    massless QCD@5 & \num{49567} & \num{2937} / \num{316} / \num{64} & \num{23.4} & \num{34.5} & \num{2.91} & \num{235} & \num{5.53} & \num{228} & \num{5.42} \\
    massive QCD@3 & \num{124} & \num{74} / \num{50} / \num{14} & \num{0.75} & \num{0.25} & \num{0.06} & \num{0.67} & \num{0.09} & \num{2.26} & \num{0.22} \\
    massive QCD@4 & \num{2687} & \num{1262} / \num{594} / \num{138} & \num{1.47} & \num{1.61} & \num{0.29} & \num{28.5} & \num{0.93} & \num{38.4} & \num{0.97} \\
    massive QCD@5 & \num{71744} & \num{26518} / \num{9107} / \num{1925} & \num{33.3} & \num{88.7} & \num{4.25} & \num{4509} & \num{18.8} & \num{5254} & \num{19.7} \\
    massless gluon VP@5 & \num{120074} & \num{8974} / \num{316} / \num{64} & \num{56.9} & \num{107} & \num{6.81} & \num{587} & \num{11.0} & \num{513} & \num{11.1} \\
    massive gluon VP@5 & \num{380242} & \num{71958} / \num{16188} / \num{3710} & \num{197} & \num{1081} & \num{22.0} & \num{12433} & \num{66.0} & \num{12408} & \num{72.3} \\
    HQET@2 & \num{9} & -- / \num{4} / \num{4} & \num{0.75} & -- & -- & \num{0.15} & \num{0.05} & \num{1.25} & \num{0.15} \\
    HQET@3 & \num{150} & -- / \num{25} / \num{25} & \num{0.75} & -- & -- & \num{0.60} & \num{0.06} & \num{2.29} & \num{0.45} \\
    HQET@4 & \num{3483} & -- / \num{227} / \num{364} & \num{1.70} & -- & -- & \num{31.8} & \num{0.63} & \num{42.8} & \num{0.90} \\
    $t\bar t\to t\bar t$@3 & \num{11638} & \num{6592} / \num{5118} / \num{1432} & \num{4.76} & \num{7.80} & \num{0.73} & \num{125} & \num{1.89} & \num{220} & \num{2.13} \\
    \bottomrule
  \end{tabular}
\caption{Performance benchmarks obtained with 32 threads, using \texttt{-k 32}.
  The number following ``@'' indicates the loop order.
  In the column ``topologies / families '' we indicate, separated by the slashes, the numbers of topologies after coarse minimisation, after fine minimisation, and the number of integral families after fine minimisation followed by partial fraction minimisation together with duplicate lines and bridges removed (``all'').
  The remaining columns indicate runtimes (in seconds) and memory usage (in GB) for each of these three minimisation modes, averaged over $3$ runs.
  These times and memory numbers vary by $\mathcal{O}(2-3\%)$ between the $3$ runs for those examples that exceed runtimes of $5$ seconds.
  }\label{tab:benchmark}
\end{table}
As benchmark examples, we use the following processes at various loop orders:\footnote{The Feynman diagrams for the examples were generated using \qgraf{}.}
\begin{itemize}
    \item ``massless QCD'': the $q \rightarrow q$ QCD self-energy (2-point function) with all particles massless
    \item ``massive QCD'': the $b \to b$ QCD self-energy (2-point function) with two internal masses $m_c$ and $m_b$
    \item ``massless gluon VP'': the $g \to g$ QCD vacuum polarisation (2-point function) with all particles massless
    \item ``massive gluon VP'': the $g \to g$ QCD vacuum polarisation (2-point function) with two internal masses $m_c$ and $m_b$
    \item ``HQET'': the $h \to h$ HQET self-energy (2-point function) with all other particles massless
    \item ``$t\bar{t} \to t \bar{t}\,$'': the 4-point function $t\bar{t} \to t\bar{t}$ in QCD with two internal masses $m_b$ and $m_t$
\end{itemize}
The benchmark results are shown in \Cref{tab:benchmark}.
We list the diagram numbers for each example at different loop orders in the second column; for the 5-loop examples, they can be in the hundreds of thousands.
The third column shows the resulting topologies after
\begin{itemize}
    \item running only the coarse (Nickel) filter; HQET diagrams are not processed by this filter (``coarse'');
    \item running the coarse (except HQET diagrams) and fine filters (``fine'');
    \item removing bridges and duplicate lines from the topologies and running in order the coarse and fine filters, the partial fraction decomposition and the reduction of the decomposition, which results in integral families (after potentially adding missing scalar products) (``all'').
\end{itemize}
Each of these three reduction modes has dedicated columns indicating the timings and memory footprint, averaged over $3$ runs for each example and mode.
These timings were obtained by subtracting from the total process time the time spent reading the diagrams.
All examples were run on a 16-core (32 threads) machine with an Intel Xeon Gold 6244 CPU using the option \texttt{-k 32}.

The high degree of parallelisation makes it possible to run several steps relatively cheaply, e.g.\ the computation of Nickel indices or canonical keys in the first stage of the fine filter.
However, there are some steps that still run serially, e.g.\ the iteration over all computed Nickel indices (which is cheap), the more expensive iteration over canonical keys, and the potential mapping of unique canonical keys onto subsectors of other canonical keys.
Depending on the complexity of the problem, if one chooses \tapir{} to run on a very large number of cores (threads) the machine might therefore spend the majority of the runtime in the single-core steps.
Additionally, transferring the necessary data to and from the parallel worker processes consumes a noticeable share of the runtime and becomes more expensive the more cores (threads) are used.
The user should therefore carefully consider how many cores (threads) a given problem requires and if they can be efficiently used.
Empirically, for some problems that are harder than the ones in \Cref{tab:benchmark} there was no significant gain between \texttt{-k 384} and \texttt{-k 32}.\footnote{The best achievable speed-up bounded by Amdahl's law depends on the nature of the problem. Hence, we refrain from giving general recommendations regarding the number of parallel workers to use.}

\section{Further changes}\label{sec:furtherchanges}
In this section, we list some other noteworthy changes to \tapir since its version 3.0 release.

Regarding diagram filters, we have added two new options:
\begin{lstlisting}[language=tapirconf]
* tapir.filter scaleless : false
* tapir.filter vertex : true :  : ft,fT,h;ft,fT,Z : 0,0,2,3
\end{lstlisting}
The first filter identifies and removes scaleless diagrams.
Certain powers of specific vertices can be kept with the second filter.\footnote{It is also possible to drop certain vertices already during diagram generation with \qgraf{} by means of vertex power counting variables.}
In this example, the vertex filter keeps all diagrams in which either of the $t\bar{t}h$ or $t\bar{t}Z$ vertices or any combination thereof occurs zero or $2-3$ times.\footnote{For details on how different filters and the intervals are combined logically, we refer the reader to Ref.~\cite{Gerlach:2022qnc}.}
Concerning the diagram filters, it is now possible to suppress the renumbering of diagrams after applying filters by using
\begin{lstlisting}[language=tapirconf]
* tapir.filter_no_rename_diagrams
\end{lstlisting}
if the original diagram numbers are needed.

Some further changes concern Feynman rules and in particular the \UFO interface.
First, for any model files it is now possible to apply certain prefactors to a propagator or vertex in the form of
\begin{lstlisting}[language=tapirconf]
* tapir.prefactor p1,p2,... : FORMSTRING
\end{lstlisting}
Here, \texttt{p1,p2,...} is a list of particle names.
If it consists of two particles only, it is interpreted as a propagator and the particles must be written in the same order as in the propagator file.
If the list has three or more particles, it is interpreted as a vertex, again to be written in the same order as in the vertex file.
The prefactor is specified in \texttt{FORMSTRING} and must be valid \FORM{} syntax, e.g.\ \texttt{tapir.prefactor g,g,g : tag3g}.
As with all other \FORM{} expressions, it is up to the user to ensure proper declarations are made in order to run the resulting \FORM{} code.

For the \UFOReader{} module, two new options have been added:
\begin{lstlisting}[language=tapirconf]
* tapir.ufo_tag_fermion_flavour
* tapir.ufo_propagator_masses
\end{lstlisting}
The first option tags fermion propagators, such that it contains an auxiliary function \texttt{flavourTag(ft,<spinor\_index\_vertex\_2>,<spinor\_index\_vertex\_1>)}, where \texttt{ft} is the particle name.
When running \tapir{} without the \texttt{q2e} compatibility flag (recommended), this option is helpful for identifying closed fermion loops later in the \FORM{} code.
The second option adds the mass of each massive particle to its propagator function as an explicit argument.
When combining \tapir{} with \texttt{exp}, \texttt{exp} automatically assigns the masses from its knowledge of the configuration through the \file{.edia} file at a later stage.
However, when running \tapir{} without \texttt{exp}, masses are needed as explicit function arguments.
In addition to these new features, we have fixed a bug in the ordering of ghost fields in vertices in these \UFO{} model files; this bug caused \qgraf{} to assign the incorrect sign to closed ghost loops.
The SM \UFO model files shipped with \tapir{} in \texttt{example/UFO/SM} have been updated accordingly.
We provide an additional version with \texttt{tapir.ufo\_propagator\_masses} enabled.
Both versions use \texttt{tapir.ufo\_tag\_fermion\_flavour}; if this feature is not needed, the user can simply add \texttt{id flavourTag(?a) = 1;} at the beginning of the \FORM{} code.

Finally, concerning the output, the most significant changes concern the \file{topology} output files.
They are now divided into several \FORM{} folds that can be included individually.
This is useful e.g.\ when performing tensor reduction, in which case one expresses the momenta in the numerator through their independent loop and external momenta, performs the tensor reduction as a second step, and only then combines the resulting scalar products into the scalar function defined in the \file{topology} file.
An example snippet of the \FORM{} code, assuming the \file{topology} file is \texttt{d2l1}, could be
\begin{lstlisting}[language=form]
#include d2l1 #NUMERATORMOMENTA
#include d2l1 #NUMERATORPRODUCTS
<TENSOR REDUCTION STEPS> (to be implemented by the user)
#include d2l1
\end{lstlisting}
The first two steps replace linearly dependent numerator momenta and scalar products in terms of the scalar products that define the integral family.
In the third step, the user has to supply the steps for tensor reduction, e.g.\ with \texttt{opiter} \cite{Goode:2024cfy}; the topology file itself does not have to be modified.
Finally, the last step executes all steps of the \file{topology} file, which ultimately produces a scalar function.

In addition, three new options
\begin{lstlisting}[language=tapirconf]
Exclude sigma particles from the .edia files
* tapir.edia_no_sigma
Add variations with absent massive lines to this topology's topsel entry
* tapir.topo_allow_absent_massive_lines
Suppress wrapping of external momenta in vertices in the .dia file
* tapir.no_exp_compat
\end{lstlisting}
have been added, each of which changes the behaviour with respect to the generation of output for \texttt{exp}; we refer the reader to the online documentation at \url{https://gitlab.com/tapir-devs/tapir} for further details.

\section{Summary}\label{sec:conclusion}
We have presented version 4.0 of the program \tapir for \FORM{}-based higher-order perturbative calculations.
The new released version brings significant improvements---mostly concerning performance---for many operations involving Feynman integral topologies and families, one of the core capabilities of \tapir{}.

In particular the topology and integral family minimisation algorithms have seen a considerable degree of change.
Beginning with the graph-based Nickel-index filter, the search for the best Nickel notation now constructs vertex labellings iteratively rather than by combinatorial counting.
This improved method has the advantage that most candidate labellings can be ruled out without computing the full notation.
Next, the fine filter using Pak's algorithm has been ported from \texttt{sympy} to a tuple-based representation realised as a C++ module operating on an integer array, which computes a canonical key of the Symanzik polynomials (\pU, \pF) as a unique identifier of a topology; the partial-fraction minimisation uses the same representation.
Concerning the identification of sub-sectors of larger topologies, the search for candidate contractions of the larger topology follows an analogous approach as the construction of the Nickel notation, supplemented by a number of necessary criteria each sequence of contractions has to satisfy.
Together, these changes in the procedure eliminate most candidate contractions before the expensive canonical key has to be computed.
If the topology $t_A$ of diagram $d_A$ maps onto topology $t_B$ after a sequence of minimisation filters, the full momentum mappings required to express $d_A$ through $t_B$ are reconstructed.
Finally, we have improved the performance with parallel workers and added support for the minimisation of Feynman diagrams containing eikonal propagators.

These improvements have been benchmarked on a number of examples and we expect them to be useful in reducing the input size of IBP reduction problems relevant for the multi-loop calculations needed for the HL-LHC and FCC programmes.

In addition, we have described several new features and bug fixes introduced since version 3.
All of these changes aim at correcting the behaviour of \tapir{} where necessary and at making it easier to use in practice.

The source code for \tapir{} is available at \url{https://gitlab.com/tapir-devs/tapir} under the GNU General Public License v3.0 (GPL-3.0).
Additionally, the repository contains installation instructions, a number of examples and detailed documentation.
\tapir{} will be actively maintained and may receive further features or completely new procedures in the future.
We therefore refer the reader to the repository as the reference for regular updates.

\section*{Acknowledgements}
We thank Tobias Huber and Matthias Steinhauser for valuable feedback regarding the manuscript.
M.L.\ acknowledges funding by the Deutsche Forschungsgemeinschaft (DFG, German Research Foundation) under grant 396021762 --- TRR 257 ``Particle Physics Phenomenology after the Higgs Discovery''.
M.L.\ acknowledges support by the Deutsche Forschungsgemeinschaft (DFG, German Research Foundation) under Germany's Excellence Strategy – Cluster of Excellence ``Color meets Flavor'', EXC 3107 --- Project-ID 533766364.
All Feynman diagrams have been drawn with \texttt{tikz-feynman} \cite{Ellis:2016jkw}.

\section*{Declaration of generative AI and AI-assisted technologies in the manuscript preparation process}
The authors have used \texttt{Claude Opus 5.5} (and earlier versions of Opus) \cite{claude} for work on the code base of the \tapir program, including identification of bugs, refactoring of existing code and suggested implementation of performance improvements.
All such code was reviewed and edited as needed by the authors.
During preparation of the manuscript \texttt{Claude} was used to check whether the description of the algorithm accurately reflects the implementation.

\bibliographystyle{elsarticle-num}
\bibliography{literature}

\end{document}

%% file: commands.tex
\newcommand{\tapir}{\texttt{tapir}\xspace}
\newcommand{\qgraf}{\texttt{qgraf}\xspace}
\newcommand{\FORM}{\texttt{FORM}\xspace}
\newcommand{\python}{\texttt{python}\xspace}
\newcommand{\UFO}{\texttt{UFO}\xspace}

\newcommand{\UFOReader}{\texttt{UFOReader}\xspace}
\newcommand{\pU}{\ensuremath{\mathcal{U}}\xspace}
\newcommand{\pF}{\ensuremath{\mathcal{F}}\xspace}

\definecolor{codegreen}{rgb}{0,0.6,0}
\definecolor{codepurple}{rgb}{0.58,0,0.82}
\definecolor{backcolour}{rgb}{0.85,0.95,1.0}

\lstdefinestyle{conffilestyle}{
    backgroundcolor=\color{backcolour},   
    commentstyle=\color{codegreen},
    keywordstyle=\color{magenta},
    stringstyle=\color{codepurple},
    basicstyle=\ttfamily,
    breakatwhitespace=false,         
    breaklines=true,                 
    captionpos=b,                    
    keepspaces=true,                                   
    showspaces=false,                
    showstringspaces=false,
    showtabs=false,                  
    tabsize=2,
}

\lstdefinelanguage{shell}
{
  morekeywords={
    \$
  },
  sensitive=false, 
  morecomment=[l][\color{codegreen}]{-},
  morestring=[b]",
}

\lstdefinelanguage{form}
{
  morekeywords={
    id,
    if,
    else,
    elsif,
    endif,
    occurs,
    exit,
    repeat,
    endrepeat,
  },
    otherkeywords={
     \#define,
     \#include,
     \#
    },
  sensitive=false, 
  morecomment=[f][\color{gray}][0]{*},
  morecomment=[f][\color{magenta}][0]{*--\#[},
  morecomment=[f][\color{magenta}][0]{*--\#]},
  morecomment=[f][\color{blue}][0]{.},
  morestring=[b]",
}

\newcommand{\CodeSymbol}[1]{\textcolor{magenta}{#1}}

\lstdefinelanguage{vrtx}
{
    morecomment=[s][\color{codegreen}]{<}{>},
    literate={\{}{{\CodeSymbol{\{}}}1
            {\}}{{\CodeSymbol{\}}}}1
            {:}{{\CodeSymbol{:}}}1
            {|}{{\CodeSymbol{|}}}1
}

\lstdefinelanguage{topsel}
{
    morecomment=[s][\color{codegreen}]{(}{)},
    literate={\{}{{\CodeSymbol{\{}}}1
            {\}}{{\CodeSymbol{\}}}}1
            {;}{{\CodeSymbol{;}}}1
}

\lstdefinelanguage{tapirconf}
{
  identifierstyle=\color{gray},
  morecomment=[f][\color{black}]{*\ tapir}
}

\newcommand{\file}[1]{{\color{green!50!blue} \texttt{#1}}}

\definecolor{codegreen}{rgb}{0,0.6,0}
\definecolor{codegray}{rgb}{0.5,0.5,0.5}
\definecolor{codepurple}{rgb}{0.58,0,0.82}
\definecolor{backcolour}{rgb}{0.95,0.95,0.92}

\lstdefinestyle{code}{
    backgroundcolor=\color{backcolour},   
    commentstyle=\color{codegray},
    keywordstyle=\color{magenta},
    stringstyle=\color{codepurple},
    basicstyle=\ttfamily\footnotesize,
    breakatwhitespace=false,         
    breaklines=true,                 
    captionpos=b,                    
    keepspaces=true,                 
    numbersep=5pt,                  
    showspaces=false,                
    showstringspaces=false,
    showtabs=false,                  
    tabsize=2,
    title=\lstname,
    belowskip=-1em,
    aboveskip = 1em
}

\newcommand\YAMLcolonstyle{\color{Maroon}\bfseries}
\newcommand\YAMLkeystyle{\ttfamily\footnotesize\color{black}\bfseries}
\newcommand\YAMLvaluestyle{\color{MidnightBlue}\bfseries}
\makeatletter

\newcommand\language@yaml{yaml}

\expandafter\expandafter\expandafter\lstdefinelanguage
\expandafter{\language@yaml}
{
  keywords={true,false,null,y,n,True,False,Null},
  keywordstyle=\color{ForestGreen}\bfseries,
  basicstyle=\YAMLkeystyle,                                 
  sensitive=false,
  comment=[l]{\#},
  morecomment=[s]{/*}{*/},
  commentstyle=\color{purple}\ttfamily,
  stringstyle=\YAMLvaluestyle\ttfamily,
  moredelim=**[il][\YAMLcolonstyle{:}\YAMLvaluestyle]{:},   
  moredelim=**[il][\YAMLvaluestyle{,}\YAMLvaluestyle]{,},   
  moredelim=**[il][\YAMLkeystyle{, }\YAMLkeystyle]{,\ },    
  moredelim=**[il][\YAMLkeystyle\texttt{\char125}\YAMLkeystyle]{\}}, 
  morestring=[b]',
  morestring=[b]",
  literate =    {---}{{\ProcessThreeDashes}}5
                {>}{{\textcolor{red}\textgreater}}1
                {|}{{\textcolor{red}\textbar}}1
                {\ -\ }{{\bfseries\ -\ }}3,
}

\lst@AddToHook{EveryLine}{\ifx\lst@language\language@yaml\YAMLkeystyle\fi}
\makeatother
\newcommand\ProcessThreeDashes{\llap{\ttfamily\footnotesize\color{MidnightBlue}\bfseries-{-}-}}

\newcounter{bla}